\documentclass[letters,fleqn,usenatbib]{mnras}
\usepackage[T1]{fontenc}
\usepackage{amsmath}
\usepackage{newtxtext,newtxmath}
\usepackage{graphicx,xcolor}
\usepackage{hyperref}
\graphicspath{{./}}
\title[Photometric Effects in \textit{Gaia} BH4]
{Periodic Photometric Variation of \textit{Gaia} BH4:\\
Ellipsoidal and Doppler Beaming Modulations}
\author[A. Binnenfeld et al.]{Avraham Binnenfeld$^{1}$\thanks{\protect\hypertarget{Hfootnote.1}{}E-mail: avrahambinn@gmail.com}, Tsevi Mazeh$^{2}$, David Ehrenreich$^{3,4}$,
\newauthor
Sahar Shahaf$^{5}$, Tomer Levy$^{2}$, Laurent Eyer$^{3}$, \L{}ukasz Wyrzykowski$^{6,7,10}$,
\newauthor
Milena Ratajczak$^{6}$, Micha\l{} Pawlak$^{8}$, Berry Holl$^{3,9}$ \\
$^{1}$Department of Astrophysical Sciences, Princeton University, Princeton, NJ 08544, USA\\
$^{2}$School of Physics and Astronomy, Tel Aviv University, Tel Aviv 6997801, Israel\\
$^{3}$Department of Astronomy, University of Geneva, Chemin Pegasi 51, CH-1290 Versoix, Switzerland\\
$^{4}$Centre Vie dans l'Univers, Faculté des sciences, Université de Genève, Quai Ernest-Ansermet 30, CH-1211 Genève 4, Switzerland\\
$^{5}$Max-Planck-Institut für Astronomie (MPIA), Königstuhl 17, 69117 Heidelberg, Germany\\
$^{6}$Astronomical Observatory, University of Warsaw, Al. Ujazdowskie 4, 00-478 Warsaw, Poland\\
$^{7}$Astrophysics Division, National Centre for Nuclear Research, Pasteura 7, 02-093 Warsaw, Poland\\
$^{8}$Division of Astrophysics, Department of Physics, Lund University, Box 118, SE-221 00 Lund, Sweden\\
$^{9}$Department of Astronomy, University of Geneva, Chemin d'Ecogia 16, CH-1290 Versoix, Switzerland\\
$^{10}$National Observatory of Athens, IAASARS,
Ioannou Metaxa and Vasileos Pavlou GR-15236 Athens, Greece
}
\date{}
\pubyear{2026}

\begin{document}
\label{firstpage}
\pagerange{\pageref{firstpage}--\pageref{lastpage}}
\maketitle

\begin{abstract}
We report detection of ellipsoidal and relativistic Doppler
beaming modulations in \textit{TESS} photometry of the black-hole short-period binary \textit{Gaia} BH4, complementing the variability reported
in the \textit{Gaia} DR4 discovery paper. A model of the two modulations together fitted simultaneously to all eight
\textit{TESS} sectors yields semi-amplitudes of
$5.59\pm0.20$ \,ppt and $3.29\pm0.53$\,ppt for the ellipsoidal and beaming modulations, respectively, consistent with the known \textit{Gaia} orbit.
Using the period and phase from \textit{TESS} alone, we infer
a mass function of
$5.5^{+3.1}_{-2.2}\,M_\odot$ from the beaming component.
The \textit{TESS} residuals reveal additional variability with a period of approximately 2 d, slightly  longer than the binary period, possibly associated with stellar rotation.
A central self-lensing event in the \textit{Gaia} BH4 system would produce a brightening
of approximately 2\,ppt for the adopted stellar parameters, if the orbital inclination is close to $90^{\circ}$.
\end{abstract}


\section{Introduction}
\label{sec:intro}

Close binaries containing dormant black holes (BHs) can reveal themselves through the changing brightness of their visible companions. Tidal distortion produces ellipsoidal modulation, predominantly at twice the orbital frequency, while Doppler beaming produces a signal at the orbital frequency, with the star brighter as it approaches the observer \citep{Zucker2007,Faigler2011}.

Both effects were detected in CoRoT-3, hosting a substellar companion, with amplitudes
and phases consistent with orbital predictions
\citep{MazehFaigler2010}.
Ellipsoidal amplitudes have also been used to place lower
bounds on companion-to-primary mass ratios and select
compact-object candidates in large photometric surveys
\citep{Gomel2021mMMR,Gomel2023Gaia}.

The detectability of detached BHs through these
effects has been explored for \textit{TESS} \citep{MasudaHotokezaka2019},
Kepler-like surveys \citep{Hu2023}, and \textit{Gaia} and \textit{TESS}
\citep{Chawla2024}.
\citet{Green2023} compiled a large sample of ellipsoidal
binaries from \textit{TESS} photometry, which \citet{Green2025}
subsequently used to search for dormant BH companions.
Beyond identifying candidates, the beaming
amplitude, together with the stellar parameters, provides an
estimate of the radial velocity (RV) semi-amplitude of the visible
star and hence constrains the mass of the unseen companion
\citep{Zucker2007}.

\begin{figure*}
\centering
\includegraphics[width=0.99\textwidth]{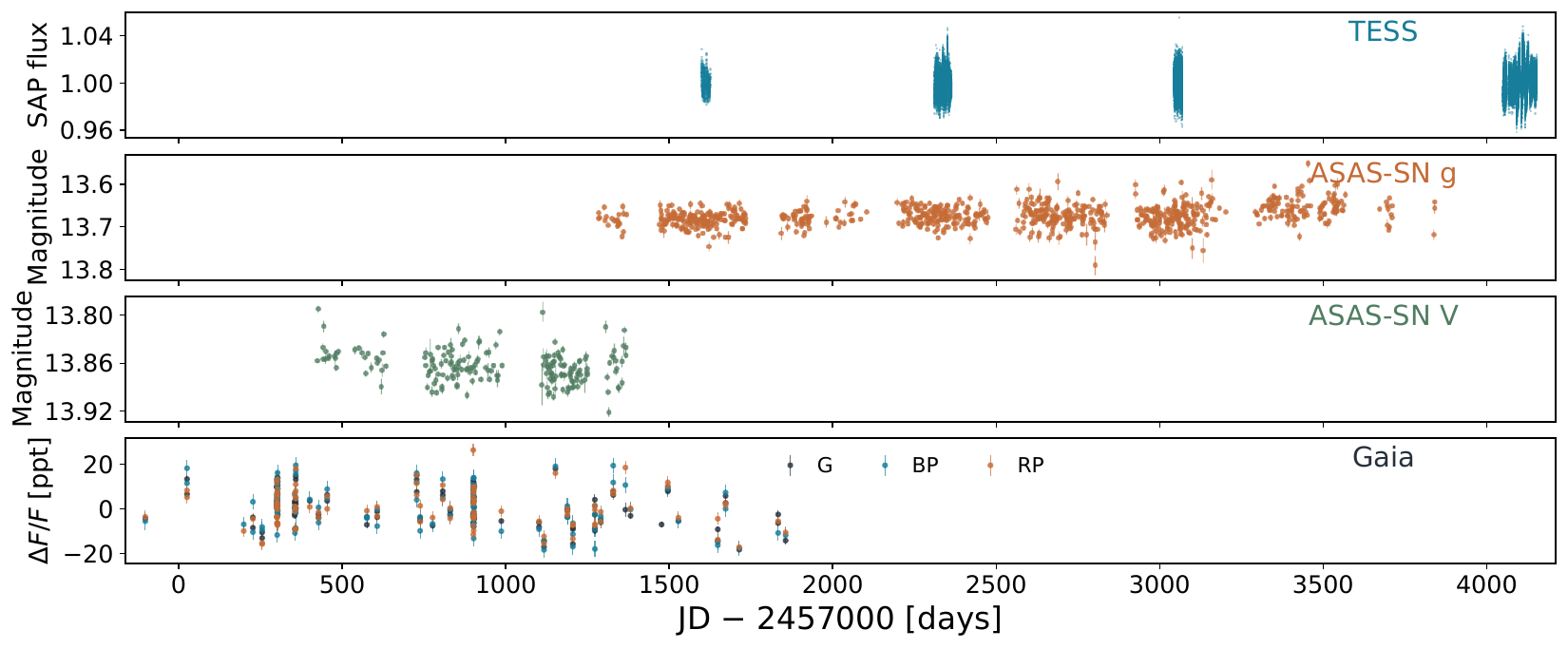}
\caption{\textit{Gaia} BH4 photometry on a common time axis: \textit{TESS} SAP, ASAS-SN $g$ and $V$, and \textit{Gaia} $G$, BP, and RP.}
\label{fig:raw}
\end{figure*}

\textit{Gaia} BH4 provides a direct test of this approach. The discovery analysis \citep{GaiaBH4} combines \textit{Gaia} RVs and astrometry, finding a nearly circular
$1.88$ d orbit, a primary mass $M_1=1.12\pm0.025\,M_\odot$,
and a BH mass $M_2=8.9\pm0.5\,M_\odot$.
The \textit{Gaia} DR4 archive solution yields $i=98^\circ\pm8^\circ$.
The discovery paper also reported \textit{Gaia} photometric variability consistent with ellipsoidal modulation and predicted a substantial Doppler beaming amplitude.
We use the extensive \textit{TESS} observations of \textit{Gaia} BH4 to study
its periodic variability and measure the ellipsoidal
and relativistic Doppler beaming modulations in their expected relative phase.

In Section~\ref{sec:data}, we present the photometric data
and our analysis. In Section~\ref{sec:discussion}, we compare
the measured ellipsoidal and beaming amplitudes with theoretical
predictions and discuss the prospects for detecting self-lensing.
We conclude in Section~\ref{sec:conclusions}.

\section{Photometry and Analysis}
\label{sec:data}
In this section, we present periodic analysis of the \textit{Gaia} BH4 \textit{TESS} photometry with two approaches. The first one looks for periodic variation without assuming any type of modulation, while the second is fitting a specific periodic model that includes the beaming and ellipsoidal effects for circular orbit, with specific relative phases.

\subsection{Generalized Lomb--Scargle Periodogram}

We use \textit{TESS} \citep{Ricker2015} Quick Look Pipeline (QLP) photometry \citep{Huang2020} from eight sectors---11, 37, 38, 64, and 99--102 for TIC~245342563 (\textit{Gaia} source~6081751760764752640). For comparison, we use 884 ASAS-SN $g$-band and
198 $V$-band measurements \citep{Shappee2014,Kochanek2017}
and \textit{Gaia} epoch photometry. Figure~\ref{fig:raw} places all three surveys on the same time axis.

In fact, \textit{Gaia} list a neighbouring source
(\textit{Gaia} DR4 6081751756466928000), approximately $7.5''$ away from \textit{Gaia} BH4, which
shows no significant modulation at either orbital harmonic,
supporting the attribution of the observed signal to \textit{Gaia} BH4.
Light from this neighbour may nevertheless slightly dilute
the \textit{TESS} modulation, though the effect is minute, given its estimated \textit{TESS}-band flux ratio relative
to BH4 of approximately $1$\%.

\begin{figure}
\centering
\includegraphics[width=0.9\columnwidth]{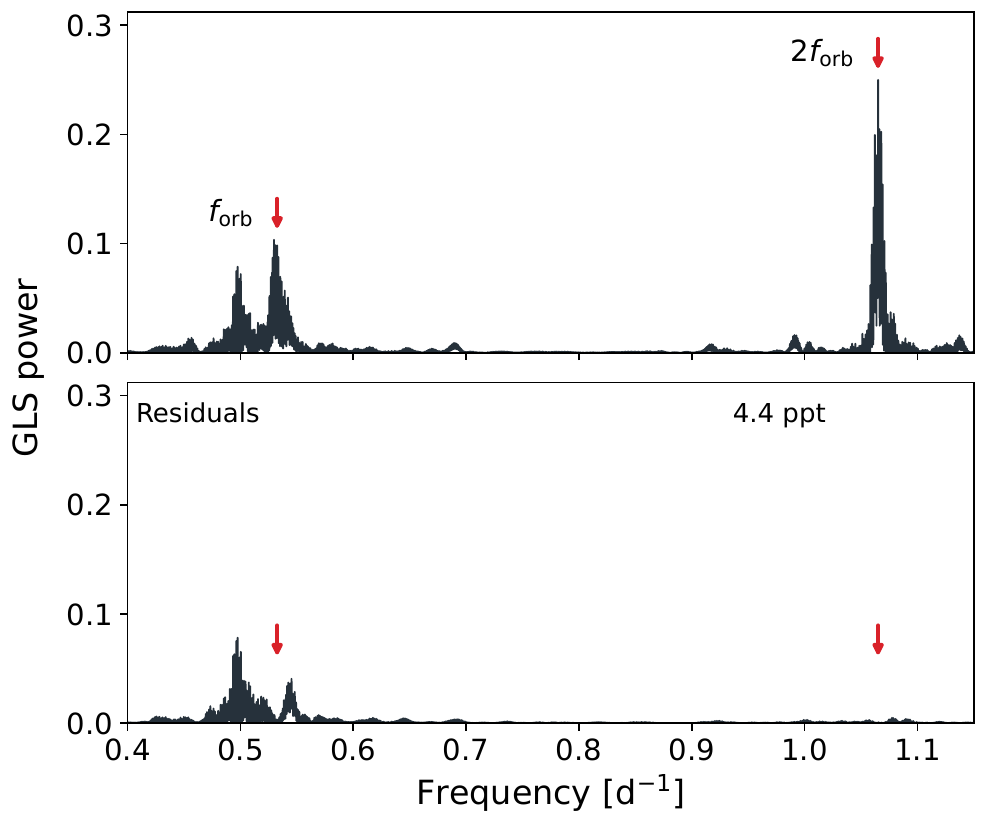}
\caption{GLS of all eight \textit{TESS} sectors after subtracting the
fitted baselines (top), and after subtracting the shared
two-harmonic model (bottom). Red arrows mark the orbital frequency and its second harmonic. The value in the lower panel is the median absolute deviation (MAD) of the residuals.}
\label{fig:combined_period}
\end{figure}

We retain \textit{TESS} measurements with zero quality flags, finite times
and positive finite SAP fluxes.
We compute a generalized Lomb--Scargle (GLS) periodogram
after subtracting a trend at each half sector, which was fitted
jointly with the two harmonics as described below.
The combined GLS of the 48,817 \textit{TESS} measurements
spanning 2552 days resolves the orbital frequency, its second
harmonic, and their aliases (Figure~\ref{fig:combined_period}).

The strongest peak in the GLS corresponds to a period that is half the orbital period.
We identify this peak with the ellipsoidal modulation, which repeats twice per orbit, yielding an orbital period of $1.877727\pm0.000012$\,d (see Table~\ref{tab:clock}). A peak at the orbital frequency is also clearly seen (Figure~\ref{fig:combined_period}).

\subsection{Ellipsoidal and Beaming Model}

To apply the two-effect model (ellipsoidal variation and Doppler beaming) to the data, we fit the relative flux of all segments simultaneously with

\begin{equation}
\frac{\Delta F}{F}=b_j(t)+\sum_{k=1}^{2}
\left[c_k\cos(k\theta)+s_k\sin(k\theta)\right],
\label{eq:free_harmonics}
\end{equation}
where $\theta=2\pi(t-t_{\rm ref})/P$ for a fixed reference time,
and $b_j(t)$ is the baseline of segment $j$
modelled as a low-order polynomial in time.
The model therefore contains the first two harmonics of the orbital frequency, $f_{\rm orb}=1/P$ and $2f_{\rm orb}$, each with free cosine and sine amplitudes $c_k$ and $s_k$.

We fit all
eight \textit{TESS} sectors simultaneously, with a shared period
and four harmonic coefficients. Both harmonic phases are
free; their relative phase is not constrained.
To account for
discontinuities, we split each sector at QLP orbit boundaries
and gaps longer than 0.2\,d. Each of the 27 segments has a quadratic
baseline if it spans at least 4\,d, a linear baseline if it
spans 1--4\,d, and a constant otherwise. The baselines and
orbital harmonics are fitted jointly; no additional
measurements are excluded.

After fitting, we set $T_0$ at a minimum of the second
harmonic. In terms of $\phi=2\pi(t-T_0)/P$, the same model becomes
\begin{equation}
\frac{\Delta F}{F}=b_j(t)+A_{\cos}\cos\phi
+A_{\rm beam}\sin\phi-A_2\cos2\phi.
\label{eq:beer}
\end{equation}
The two minima leave a $P/2$ ambiguity; we choose the branch
with $A_{\rm beam}>0$. Following the BEER convention
\citep{Faigler2011}, this is the photometric estimate of
conjunction with the BH in front. Here $A_2$ is the ellipsoidal semiamplitude, while
$A_{\rm beam}$ is the component of the first harmonic
at the expected beaming phase. The full first-harmonic
semiamplitude is $A_1=(A_{\rm beam}^2+A_{\cos}^2)^{1/2}$.

\begin{figure}
\centering
\includegraphics[width=\columnwidth]{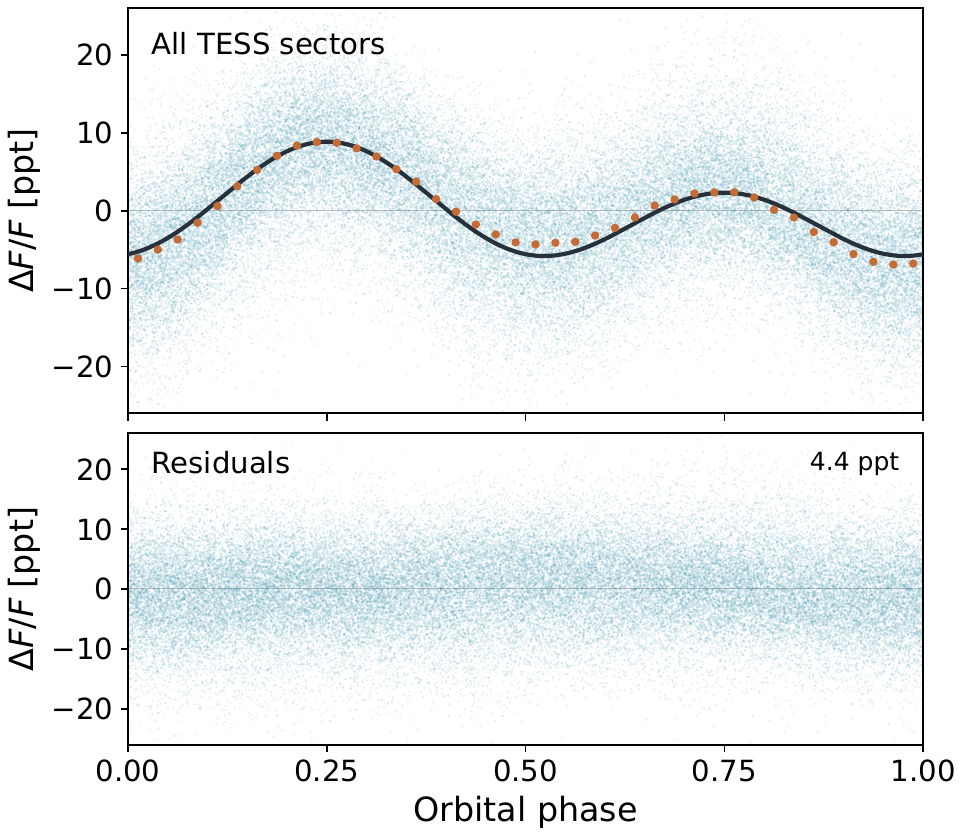}
\caption{All eight \textit{TESS} sectors folded on the photometric
ephemeris, with the joint ellipsoidal and beaming fit (top) and
unbinned residuals (bottom). Orange circles show 40 phase
bins for display. The value in the lower panel is the unscaled MAD of the unbinned residuals.}
\label{fig:photometry}
\end{figure}

We determine the orbital period and both harmonic phases from \textit{TESS} alone. We estimate their uncertainties from 2000 wild-bootstrap realizations of the residuals using five-day blocks.
For the amplitude measurements we set $A_{\cos}=0$ in Equation~\ref{eq:beer} and write $A_{\rm ellip}=A_2$. We refit $P$, $T_0$ and both amplitudes jointly with the same baselines using \textit{TESS} alone. This ellipsoidal and beaming fit gives $P=1.877730\pm0.000014$\,d and $T_0=2460538.4793\pm0.0081$\,BJD$_{\rm TDB}$. Figure~\ref{fig:photometry} shows the fit and its residuals.

Table~\ref{tab:clock} compares the \textit{TESS} periods from the GLS and the free-phase two-harmonic fit with the published \textit{Gaia} orbital and doubled photometric periods.
As an independent check, we also fit a circular orbit to the 26 valid \textit{Gaia} RVs, allowing for additional scatter.
All derived periods are close to each other, although the two-harmonic period is $6.1$\,s shorter than the \textit{Gaia} RV--astrometric solution.

\begin{table}
\centering
\caption{Orbital periods and conjunction times.}
\label{tab:clock}
\small
\setlength{\tabcolsep}{3pt}
\renewcommand{\arraystretch}{1.4}
\begin{tabular}{lll}
\hline\hline
Source & $P$ [d] & $T_0-2460000$ [d] \\
\hline
\textit{TESS} GLS$^{a}$
& $1.877727\pm0.000012$ & --- \\[3pt]
\textit{TESS} photometric fit$^{a}$
& $1.877731\pm0.000015$
& $538.4703\pm0.0054$ \\[3pt]
\textit{Gaia} RV + astrometry$^{b}$
& $1.877802\pm0.000012$ & --- \\[3pt]
\textit{Gaia} photometry$^{b}$
& $1.877884\pm0.000016$ & --- \\[3pt]
\textit{Gaia} RV-only fit$^{a,c}$
& $1.877789\pm0.000033$
& $538.5065\pm0.0493$ \\
\hline
\end{tabular}

\smallskip
\begin{minipage}{\columnwidth}
\footnotesize
$^{a}$ This work. \quad
$^{b}$ \textit{Gaia} BH4 discovery paper. \quad
$^{c}$ Assuming $e=0$.
\end{minipage}
\end{table}

\subsection{ASAS-SN and \textit{Gaia} photometry}

\begin{figure}
\centering
\includegraphics[width=\columnwidth]{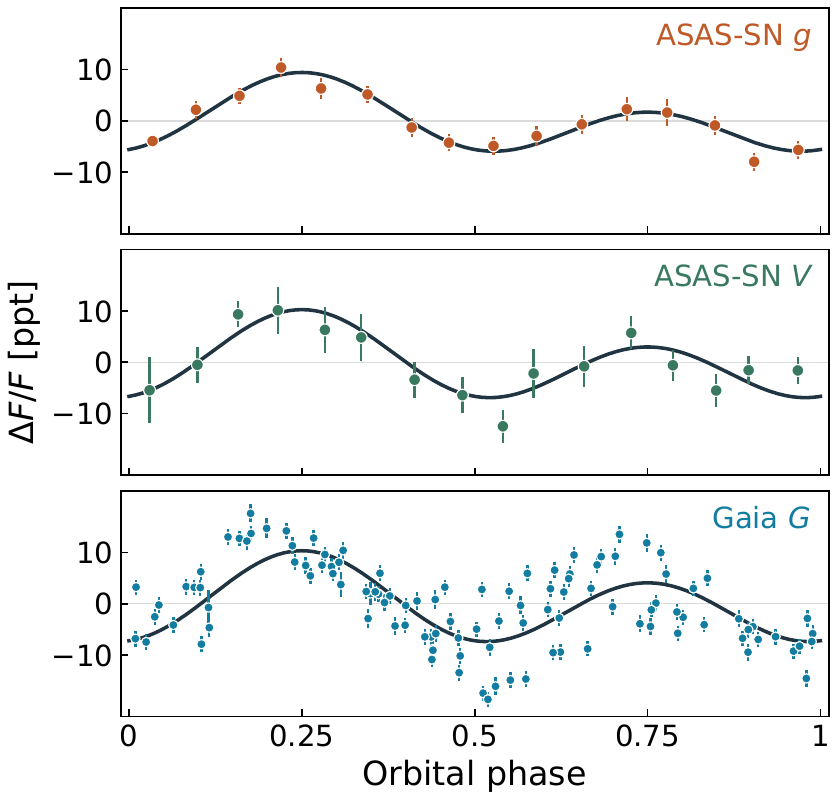}
\caption{ASAS-SN $g$ and $V$ and \textit{Gaia} $G$ photometry folded
on the \textit{TESS} ellipsoidal and beaming ephemeris. ASAS-SN points show weighted means
and their standard errors in 16 phase bins. \textit{Gaia} points
show individual measurements. Curves show separate
ellipsoidal and beaming fits to the unbinned data.}
\label{fig:asassn}
\end{figure}

The fitted semi-amplitudes of \textit{TESS} data for \textit{Gaia} BH4 are
\begin{equation}
A_{\rm beam}=3.29\pm0.53\,{\rm ppt},\qquad
A_{\rm ellip}=5.59\pm0.20\,{\rm ppt}.
\end{equation}
Here we compare those amplitudes to the modulation seen in \textit{Gaia} and ASAS-SN $V$ and $g$ photometry \citep{Shappee2014,Kochanek2017,Hart2023}, where
we fit the two ellipsoidal and beaming amplitudes separately in each band, fixing $P$ and $T_0$ to the joint \textit{TESS} ellipsoidal and beaming ephemeris (Figure~\ref{fig:asassn}). For ASAS-SN, we allow a separate offset for each camera and year.

Table~\ref{tab:amplitudes} compares the measured semi-amplitudes across the three surveys. For ASAS-SN and \textit{Gaia}, we estimate the uncertainties using 2000 wild-bootstrap realisations with 30-day blocks, drawing $P$ and $T_0$ together from the \textit{TESS} ellipsoidal and beaming bootstrap. All measurements are consistent with each other.

\begin{table}
\centering
\caption{Ellipsoidal and beaming semi-amplitudes in \textit{TESS}, ASAS-SN and \textit{Gaia} photometry. $N$ is the number of measurements used in each fit.}
\label{tab:amplitudes}
\small
\setlength{\tabcolsep}{5pt}
\renewcommand{\arraystretch}{1.3}
\begin{tabular}{lrrr}
\hline\hline
Source & $N$ & $A_{\rm beam}$ [ppt] & $A_{\rm ellip}$ [ppt] \\
\hline
\textit{TESS}         & 48\,817 & $3.29\pm0.53$ & $5.59\pm0.20$ \\
ASAS-SN $g$  & 881     & $3.87\pm0.96$ & $5.58\pm0.69$ \\
ASAS-SN $V$  & 198     & $3.64\pm1.84$ & $6.64\pm1.35$ \\
\textit{Gaia} $G$     & 113     & $3.13\pm1.20$ & $7.21\pm0.82$ \\
\hline
\end{tabular}
\end{table}

\subsection{\textit{TESS} sector by sector analysis}

\begin{figure*}
\centering
\includegraphics[width=0.99\textwidth]{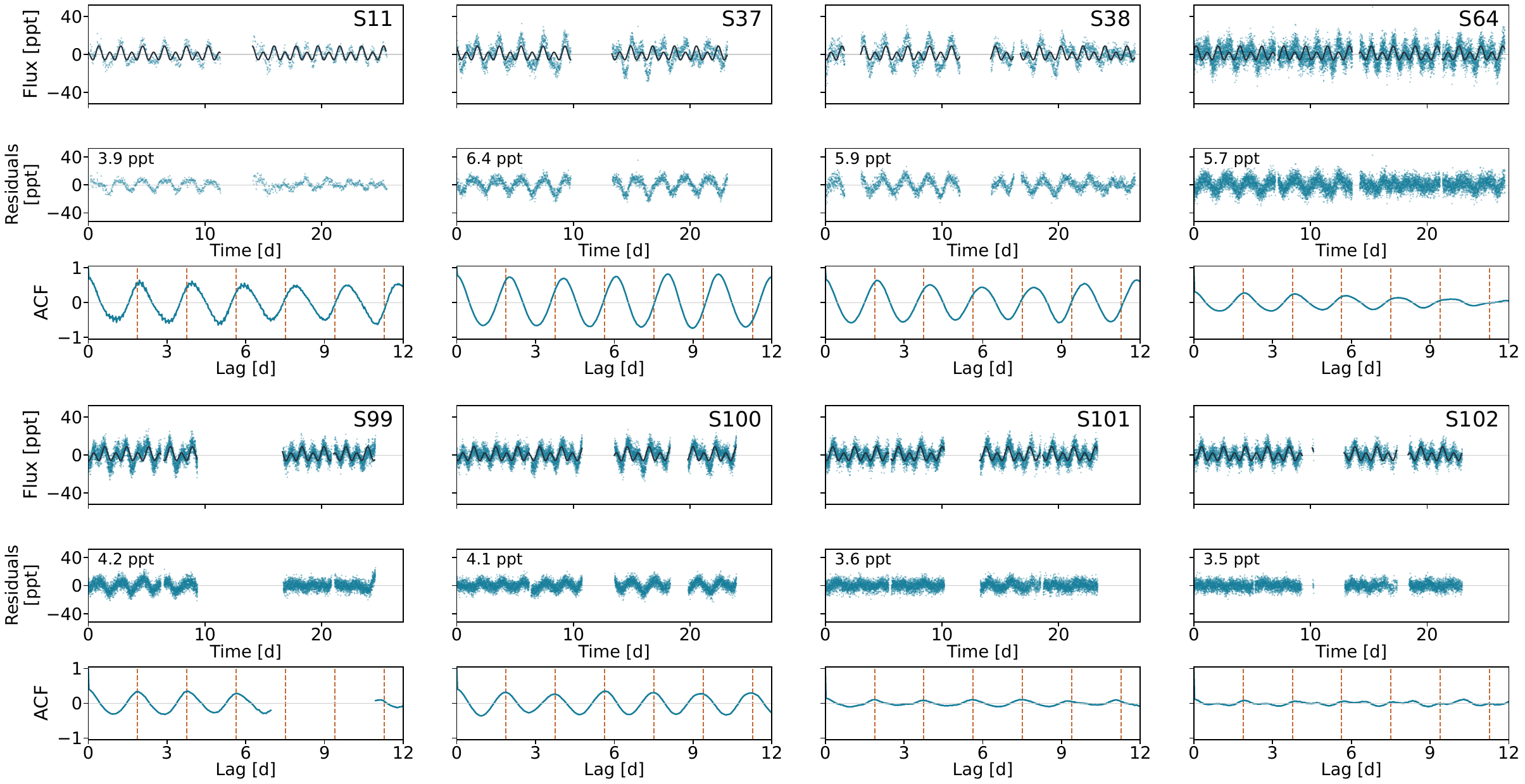}
\caption{\textit{TESS} photometry sector by sector analysis.
Each sector shows the baseline-corrected flux and shared
ellipsoidal and beaming fit (top), unbinned residuals
(middle), and the residual ACF (bottom). The numbers in the middle panels give the MAD in each sector. Time is measured
from the first observation in each sector. Dashed red lines in the ACF panels mark the orbital period and its multiples.}
\label{fig:unfolded}
\end{figure*}

We now turn to analyzing the sector by sector \textit{TESS} photometric modulation.
Figure~\ref{fig:unfolded} shows for each sector the baseline-corrected flux and the shared
ellipsoidal and beaming model (top), the photometric residuals
(middle) and the ACF of the residual (bottom). The MAD of the residuals of each sector is given in the middle panels. Time is measured
from the first observation in each sector. Dashed lines in the ACF panels
mark the orbital period and its multiples.

It seems as if the residuals retain a coherent variability near the
orbital timescale, although the amplitude and exact period of the residuals vary from sector to sector. In some sectors, the residual modulation is clearly longer than the $1.877$ d main modulation.
This is also seen in the GLS analysis of the residuals of the whole \textit{TESS} data set (bottom panel of Figure~\ref{fig:combined_period}), where the strongest peak
is near 2.01\,d.
Injection of simulated 1.5-day ellipsoidal and beaming signals with white
noise, sampled at the actual \textit{TESS} observation times,
 did not produce a comparable residual peak near two days.

\section{Discussion}
\label{sec:discussion}
\subsection{Ellipsoidal Modulation and Doppler Beaming}
\label{sec:signals}

The measured amplitudes of \textit{Gaia} BH4 photometry are close to those expected. The discovery paper predicted an
ellipsoidal semi-amplitude of approximately 6\,ppt,
depending on the stellar radius and the limb- and
gravity-darkening coefficients \citep{GaiaBH4,Morris1993}.
For Doppler beaming, the expected semi-amplitude is
$A_{\rm beam}=BK_1/c$, where $B$ depends on the stellar
spectrum and passband. With
$K_1=320$\,km\,s$^{-1}$, we
expect
a beaming semi-amplitude of 3.2--3.5\,ppt.
Both measured semi-amplitudes are consistent with the model.

We can reverse the argument and use the beaming modulation to provide a photometric estimate of $K_1$, as demonstrated for the white-dwarf companion KOI-74 and subsequently checked with RVs \citep{vanKerkwijk2010,Ehrenreich2011}. The \textit{TESS} ellipsoidal and beaming amplitude of $3.29\pm0.53$\,ppt gives $K_{\rm phot}=300\pm50$\,km\,s$^{-1}$ for a 5750\,K spectrum. Assuming a circular orbit, we obtain a mass function of
$f_{\rm beam}=5.5^{+3.1}_{-2.2}\,M_\odot$, consistent with a BH companion.

\subsection{Coherent residuals}
After removing the ellipsoidal and beaming model from each \textit{TESS} sector separately, the residuals still show a clear periodic modulation, whose amplitude and period change from sector to sector. Its origin is not yet clear.

One possibility is that the stellar rotation period differs slightly from the orbital period, i.e. the system has not yet reached full synchronization. In that case the tidal bulge is not fixed on the stellar surface. Spots carried by the asynchronously rotating star would add a further signal near, but not exactly at, the orbital frequency. The small eccentricity reported in the discovery paper
would imply a slightly shorter rotation period under
pseudo-synchronization \citep{Hut1981}.
Alternatively, the longer period observed here could
reflect differential rotation, with spots at higher
stellar latitudes rotating more slowly than the
synchronized equator \citep{Lurie2017}.

To further study this phenomenon, we need additional radial velocity measurements to constrain the eccentricity and accurate photometry to understand the stellar modulation.

\subsection{Self-lensing and follow-up}

The short orbital period of \textit{Gaia} BH4 might motivate a search for
self-lensing events, in which the BH gravitationally magnifies the
visible star near foreground conjunction
\citep{Maeder1973,Agol2003}.
Self-lensing by white dwarfs was recently detected
using \textit{Gaia} DR4 astrometry and \textit{TESS}
photometry \citep{Kawahara2026,Rowan2026}.
For \textit{Gaia} BH4,
Einstein radius
is $R_{\rm E}\simeq0.0323\,R_\odot$ and stellar radius
 $R_\star\simeq1.33\,R_\odot$, the source-size parameter is
$\rho=R_\star/R_{\rm E}\simeq41$, making finite-source effects
essential.

Integrating
the point-lens magnification over the limb-darkened stellar
disc, adopting a linear limb-darkening coefficient of $u=0.6$,
a central passage produces a peak brightening
of approximately $1.5\,{\rm ppt}$,
with
a full width at half maximum of approximately 80 minutes
and a limb-to-limb crossing time of approximately 83 minutes.
The amplitude and duration depend strongly on the projected
impact parameter: grazing passages are shorter and weaker,
while a BH trajectory missing the stellar disc produces a
much smaller signal. For this reference geometry, a
stellar-disc crossing requires
$|i-90^\circ|\lesssim5.5^\circ$.

We find no significant self-lensing signal in \textit{TESS}.
Including the \textit{Gaia} RV ephemeris uncertainty, the 95\%
upper limits on the peak brightening are approximately
1 \,ppt for recurring pulses lasting 30 or
60 minutes. These limits fall below the
central-passage prediction, although its longer duration
was not tested; weaker or grazing events remain possible.

\textit{CHEOPS} \citep{Benz2021} could provide the precise high-cadence photometry needed to search for a fainter self-lensing pulse, probably with repeated visits.
New RVs should first reduce the uncertainty in the
conjunction times, allowing shorter, better-timed
\textit{CHEOPS} visits.

\section{Conclusions}
\label{sec:conclusions}

\textit{TESS} photometry reveals ellipsoidal and relativistic
Doppler beaming modulations of \textit{Gaia} BH4, extending the photometric
picture established by \textit{Gaia}.
ASAS-SN photometry supports
this interpretation.
The \textit{TESS} beaming amplitude yields
a mass function consistent with a black-hole companion, with the period
and phase determined by photometry alone.
This is a
first demonstration of the potential of beaming to
weigh dormant BHs.

Although both signals were present in the archival \textit{TESS}
photometry, we identified them only following the \textit{Gaia}
discovery. Interestingly, \citet{Green2023} explicitly
excluded systems with $A_1>A_2$ from their sample of
ellipsoidal binaries that might have BH companions \citep{Green2025}. \textit{Gaia} BH4
has failed this criterion, given its catalogue
amplitude ratio of $A_1/A_2\simeq1.1$, compared with the actual ratio
$A_1/A_2\simeq0.6$ derived from our joint ellipsoidal and
beaming fit. The analysis presented here suggests that a new search with somewhat different filters might discover new short-period BH binaries.

\section*{Acknowledgements}

This work uses data from the \textit{TESS} mission, the ASAS-SN survey, and the ESA \textit{Gaia} mission, processed by the Gaia Data Processing and Analysis Consortium. \textit{TESS} light curves were obtained from the Mikulski Archive of Space Telescopes. S.S. acknowledges support from the European Research Council for the ERC Advance Grant (101054731). D.E. acknowledges support from the Swiss National Science Foundation (SNSF) for project 2000-1-243070 MIRAGE. We used ChatGPT (OpenAI) to assist with code development and language editing.

\section*{Data Availability}

The \textit{TESS}, \textit{Gaia}, and ASAS-SN observations analysed in this work are publicly available from their respective archives.

\label{lastpage}
\end{document}